\documentclass{article}
\usepackage{spconf}
\usepackage{graphicx}
\usepackage{cite}
\usepackage{url}
\usepackage{booktabs}
\usepackage{microtype}
\usepackage{import}
\usepackage{eso-pic}
\usepackage{algorithm}
\usepackage{algpseudocode}
\usepackage[caption=false,font=footnotesize,farskip=2pt,captionskip=2pt]{subfig}

\usepackage{amssymb,amsmath}
\usepackage{xspace}
\usepackage{bm}
\usepackage{bbm}
\usepackage{mathtools}
\let\originalleft\left
\let\originalright\right
\renewcommand{\left}{\mathopen{}\mathclose\bgroup\originalleft}
\renewcommand{\right}{\aftergroup\egroup\originalright}

\newcommand{\mat}[1]{{\bm{#1}}} % matrices
\renewcommand{\vec}[1]{{\bm{#1}}} % vectors
\renewcommand{\j}{{\mathrm{j}}}
\newcommand{\e}{{\mathrm{e}}}

\newcommand{\epow}[1]{{\e^{\mkern 2mu #1}}}
\def\va{{\vec{a}}}

\def\vd{{\vec{d}}}

\def\vw{{\vec{w}}}

\def\vy{{\vec{y}}}

\def\mI{{\mat{I}}}

\def\mW{{\mat{W}}}

\makeatletter
\ifcsname keywords\endcsname\else

\fi
\makeatother

\title{High-Precision Analog Beamforming with Off-the-Shelf Phased Arrays}

\name{Dominic K.~Olson and Ian P.~Roberts\thanks{This work was supported in part by the U.S. Department of Transportation Federal Highway Administration Small Business Innovation Research Program under Contract No. 6913G626C100003.}}
\address{Department of Electrical and Computer Engineering \\
University of California, Los Angeles (UCLA), Los Angeles, CA USA\\
\{domkolson, ianroberts\}@ucla.edu}

\begin{document}
\ninept

% IEEE copyright notice (bottom of first page only)
\AddToShipoutPictureBG*{%
  \AtPageLowerLeft{%
    \raisebox{0.45in}{\makebox[\paperwidth]{%
      \parbox{\textwidth}{\footnotesize\centering
        \copyright~2026 IEEE. Personal use of this material is permitted. Permission from IEEE must be obtained for all other uses, in any current or future media, including reprinting/republishing this material for advertising or promotional purposes, creating new collective works, for resale or redistribution to servers or lists, or reuse of any copyrighted component of this work in other works.%
      }}}}}

\maketitle

\begin{abstract}
Executing sophisticated beamforming techniques on real phased array front-ends can be considerably difficult due to non-idealities associated with analog amplitude and phase control hardware. 
This work aims to highlight the detrimental effects of these imperfections on a variety of beamforming techniques, and proposes a method to overcome them through characterization of phased array front-ends and discrete optimization.
To accomplish these objectives, a 60~GHz phased array platform is used to collect extensive measurements and experimentally evaluate the proposed technique.
These results indicate that, when compared to methods that neglect hardware characteristics, our approach yields beams that reliably offer greater null depth and lead to better performance on downstream estimation tasks.
Ultimately, this paper's contributions can be used to improve the translation of state-of-the-art beamforming techniques to practice, and can motivate future research in hardware-aware beam design.
\end{abstract}

\section{Introduction}
\label{sec:intro}

The use of multiple antennas has become ubiquitous in modern radar and communication systems.
Beamforming techniques, which weight the signal at each antenna, can maximize gain in one or more directions \cite{convex_beamforming_2010,barneto_jcas_fd}, cancel interference \cite{nullifi}, enable compressed sensing estimation \cite{compressive_beamforming}, and facilitate other objectives through deep learning \cite{site_specific}.
As the number of antennas increases, transceivers typically employ analog-only or hybrid beamforming architectures, relying on analog circuits instead of digital processing to apply weights.
This approach enables the use of large antenna arrays at lower cost, but hardware non-idealities can make it challenging to perfectly realize a desired beam.
If not attended to, these imperfections can distort the realized beam's shape or properties \cite{bakr_quantization, statistical_model_radiation_pattern}.

In this work, we present two contributions highlighting how beamformer non-idealities can and should be considered in the development and implementation of beamforming techniques.
First, we show how characterization measurements can be incorporated in beam design, and demonstrate the advantages of this method over ideal assumptions.
While some past work focuses on characterization measurement techniques \cite{comet_floyd, boumaiza_phase_shifter_cal}, this work directly incorporates these measurements in discrete beam design rather than treating them as a separate calibration step (e.g., choosing a few best realizable weights for a lower-precision table).

Secondly, we propose a \textit{task-specific} discrete optimization method for choosing beam weights that produce beams with desirable properties.
This is experimentally demonstrated to offer improvement over blind projection (i.e., nearest rounding) methods.
Some prior research literature considers discrete, nonuniform phase-only beamforming, presenting analytical \cite{do_lozano_minkowski}, heuristic \cite{cabric_ris_discrete_phase}, and measurement-based \cite{mmwave_calib_ch_est} methods to design beams that maximize gain in a particular direction or over a given channel.
However, they do not address more complicated objectives such as nulling and estimation, and do not generalize particularly well to the additional flexibility and complexity provided by arrays with both phase and amplitude control.
Other work does consider the commonly used vector modulator beamforming architecture that offers both phase and amplitude control, but makes the assumption that a uniform grid of weights can be produced \cite{vector_modulator_bf, analog_zf_nulldepth, bakr_quantization}.

\section{System Model}
\label{sec:system_model}

\begin{figure}[!t]
    \centering
    \includegraphics[width=\linewidth]{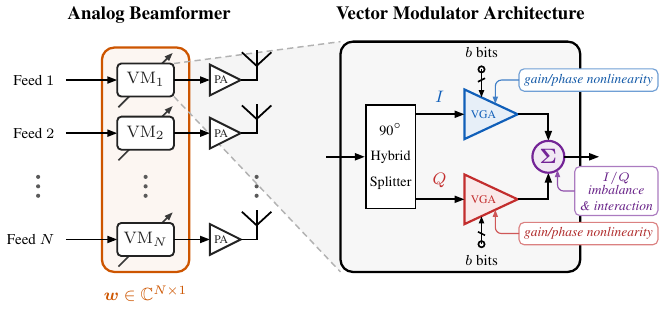}
    \caption{Functional schematic of a transmit beamformer employing vector modulators for gain and phase control by separately tuning the I and Q branches at each antenna.}
    \label{fig:abf_vm}
\end{figure}

We consider an $N$-element phased array, where each element is equipped with a vector modulator for gain and phase control, as commonly employed in modern systems \cite{phase_shifter_magazine, phase_shifter_survey}.
A vector modulator consists of three stages: I/Q generation, variable gain control, and vector summation, as shown in Fig.~\ref{fig:abf_vm}.
During I/Q generation, the input signal is divided into two paths which differ in phase by $90^\circ$, perhaps by using a hybrid coupler. 
Then, variable gain amplifiers (VGAs) or variable attenuators are used to control the gain of each path.
Finally, the two signals are summed together.

\begin{figure}[!t]
    \centering
    \includegraphics[width=\linewidth]{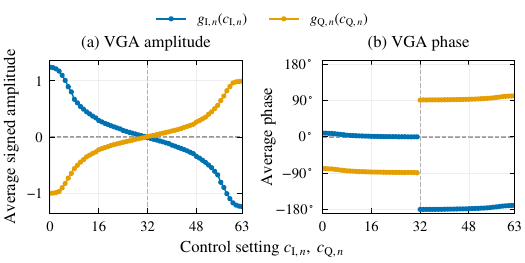}
    \caption{Measured data illustrating the nonlinearity of the gain and phase response of the I and Q branches with respect to control setting.}
    \label{fig:vga_amp_phase}
\end{figure}

The use of the vector modulator structure has a few implications for beamforming.
Firstly, while vector modulators are implemented by analog circuits, they are typically digitally controlled with $b$ bits of precision per I/Q branch.
Mathematically, this means the control states for the I and Q branches, $c_{\mathrm{I}, n}$ and $c_{\mathrm{Q}, n}$, must be in the set $\mathcal{C} = \{0, 1, \dots, 2^b - 1\}$.
For convenience,  $c_n \triangleq (c_{\mathrm{I}, n}, c_{\mathrm{Q}, n})$ is the tuple of both control settings, corresponding to an individual complex beam weight.

Additionally, non-idealities in the $N$ analog vector modulators can manifest as nonlinear gain control, saturation, gain-dependent phase variation, I/Q imbalance, and I/Q branch interaction.
The beam weight $w_n$ physically realized by $c_n$ can then be represented as a combination of these effects:
\begin{equation}
    w_n(c_n) = g_{\mathrm{I}, n}(c_n) + \j \, g_{\mathrm{imb}, n} \epow{\j \phi_{\mathrm{imb}, n}} \, g_{\mathrm{Q}, n}(c_n).
\label{eq:vm_nonideal}
\end{equation}
In this expression, $g_{\mathrm{imb}, n}$ and $\phi_{\mathrm{imb}, n}$ are I/Q gain and phase imbalance, respectively.
Complex gain produced by the I branch $g_{\mathrm{I}, n}(c_n)$  depends primarily on $c_{\mathrm{I}, n}$ but also on $c_{\mathrm{Q}, n}$ due to interaction between the two branches.
Analogously, $g_{\mathrm{Q}, n}(c_n)$ is the gain produced by the Q branch.
An example of measured data for these functions is represented in Fig.~\ref{fig:vga_amp_phase}.
Finally, due to the VGA-based structure, each element's maximum amplitude is constrained by what is achievable by the I/Q branches.
Altogether, the set of physically realizable beam weights for the $n$th vector modulator is
\begin{align}
    \mathcal{W}_n = \{\, w_n(c_n) \;:\; c_{\mathrm{I}, n}, c_{\mathrm{Q}, n} \in \mathcal{C} \,\} \subset \mathbb{C},
\end{align}
so there are $2^{2b}$ possible weights.
There is therefore a discrete set $\bm{\mathcal{W}}=\mathcal{W}_1\times\cdots\times\mathcal{W}_N \subset \mathbb{C}^N$, which contains the $2^{2Nb}$ possible beam weight vectors, from which beam weights $\vw$ can be chosen. 

In the following sections, we denote the array response in a particular direction $\theta$ as $\va(\theta)$.
It is important to note that the non-idealities discussed in this section arise from the implementation of the beamformer (and its control) rather than the array itself, and are thus distinct from and independent of array calibration errors and mutual coupling, phenomena whose effects and mitigation strategies are well explored in array processing literature \cite{van_trees_optimum_array_processing}.

\section{Proposed Method}
\label{sec:method}

\begin{figure}[!t]
    \centering
    \includegraphics[width=\linewidth]{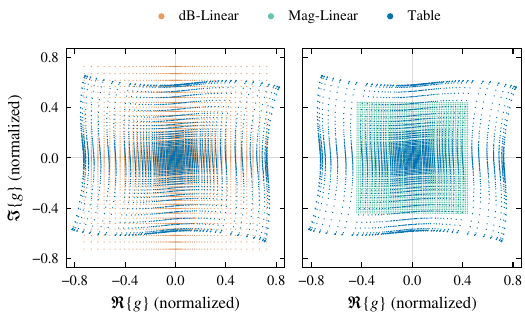}
    \caption{Comparison of measured vector modulator states with measurement-free baselines: magnitude stepped (Mag-Linear) and dB-stepped (dB-Linear).}
    \label{fig:naive_vs_lut}
\end{figure}

Clearly, selecting realizable beam weights $\vw$ from $\bm{\mathcal{W}}$ requires $\bm{\mathcal{W}}$ to be known or approximated.
Without knowledge of the specific hardware, prior work assumes magnitude-stepped (Mag-Linear) and dB-stepped (dB-Linear) models \cite{vector_modulator_bf, analog_zf_nulldepth, bakr_quantization}.
Alternatively, we propose obtaining the true values in $\bm{\mathcal{W}}$ through characterization measurements (Table).
A comparison of the three schemes, including example measurements, is shown in Fig.~\ref{fig:naive_vs_lut}.

\begin{figure}[!t]
    \centering
    \includegraphics[width=0.8\linewidth]{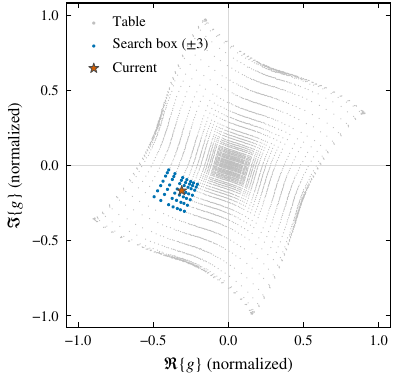}
    \caption{Illustration of the search optimization technique.
    After initialization, adjacent settings within a $\pm 3$ search box are considered, and the one that minimizes the task-specific objective is chosen.
    This is repeated multiple times.}
    \label{fig:search}
\end{figure}

Once the achievable set $\bm{\mathcal{W}}$ is chosen, selecting the discrete weights from it can be achieved in various ways.
A typical approach is to design a beam with continuous weights $\tilde{\vw} \in \mathbb{C}^N$, scale the vector so all weights fit within their corresponding $\mathcal{W}_n$, and choose the nearest entry in $\mathcal{W}_n$ for each weight.
This approach treats any difference between the desired beam and the one that is actually realized as an unavoidable quantization error, rather than something that could be strategically minimized.
In this work, we instead propose minimizing a \textit{task-specific} objective function $J(\vw)$.
In this case, the initial weights $\vw_\mathrm{init}$ are designed using the baseline nearest-setting rounding strategy, but then further optimized through a search.
To perform this optimization, we consider a coordinate descent method, in which the elements are iterated through, and a local search is performed on the weights of one element at a time, with this process repeating several times.
This process, expressed in Alg.~\ref{alg:optimization} and visualized in Fig.~\ref{fig:search}, results in a local optimum rather than a global one, but is computationally much cheaper than an exhaustive search, and performs well empirically.
Improvements to the search procedure with reduced complexity or optimality guarantees would be valuable future work.

\begin{algorithm}[H]
\caption{Hardware-Aware Beam Design}
\begin{algorithmic}[1]
  \Require Array manifold $\va(\theta)$ in region of interest
  \Ensure Optimized beam weights $\vw$
  \State Initialize $\vw \gets \tilde{\vw}$ based on task
  \While{not converged}
    \For{$n$ in $1, 2, ..., N$, then $N, ..., 1$}
      \For{$w_n'$ in the search box}
        \State \textbf{if} $J(\vw') < J(\vw)$ \textbf{then} $w_n \gets w_n'$
      \EndFor
    \EndFor
  \EndWhile
  \State \Return $\vw$
\end{algorithmic}
\label{alg:optimization}
\end{algorithm}

\subsection{Null Forming}
As a case study, we consider null forming, where the goal is to minimize (or completely eliminate) power in a direction $\va(\theta_\mathrm{null})$ while steering power in a desired direction $\va(\theta_\mathrm{lobe})$.
Typically, this is accomplished through null-space projection, where a conjugate beam is formed in the desired direction, and then the component in the null direction is removed.
Mathematically, this process is
\begin{align}
\tilde{\vw}_\mathrm{NSP} = \Bigg(\mI - \frac{\va(\theta_\mathrm{null})\va(\theta_\mathrm{null})^*}{\|\va(\theta_\mathrm{null})\|_2^2}\Bigg)\va(\theta_\mathrm{lobe}),
\end{align}
which can subsequently be rounded to the nearest settings in $\bm{\mathcal{W}}$.

In contrast, in our proposed search-based method, we instead choose $\vw$ with the objective of minimizing null-to-lobe response ratio, additionally constraining the main-lobe gain reduction to be at maximum $\alpha$ (set to $-0.2$ dB in our experiment) when compared to an initial $\tilde{\vw}$:
\begin{align}
    \begin{aligned}
    \min_{\vw\in\bm{\mathcal{W}}}\quad & J(\vw) = \frac{\big|\va(\theta_\mathrm{null})^{*}\vw\big|^2}{\big|\va(\theta_\mathrm{lobe})^{*}\vw\big|^2}\\
    \mathrm{s.t.}\quad & \big|\va(\theta_\mathrm{lobe})^{*}\vw\big| \;\ge\; \alpha\,\big|\va(\theta_\mathrm{lobe})^{*}\tilde{\vw}\big|
    \end{aligned}
\end{align}
This can be performed with the initial beam as either a conjugate beam or a nullspace projected beam. We consider the former due to its simplicity and high-gain characteristics.

\begin{figure}[!t]
    \centering
    \includegraphics[width=0.8\linewidth]{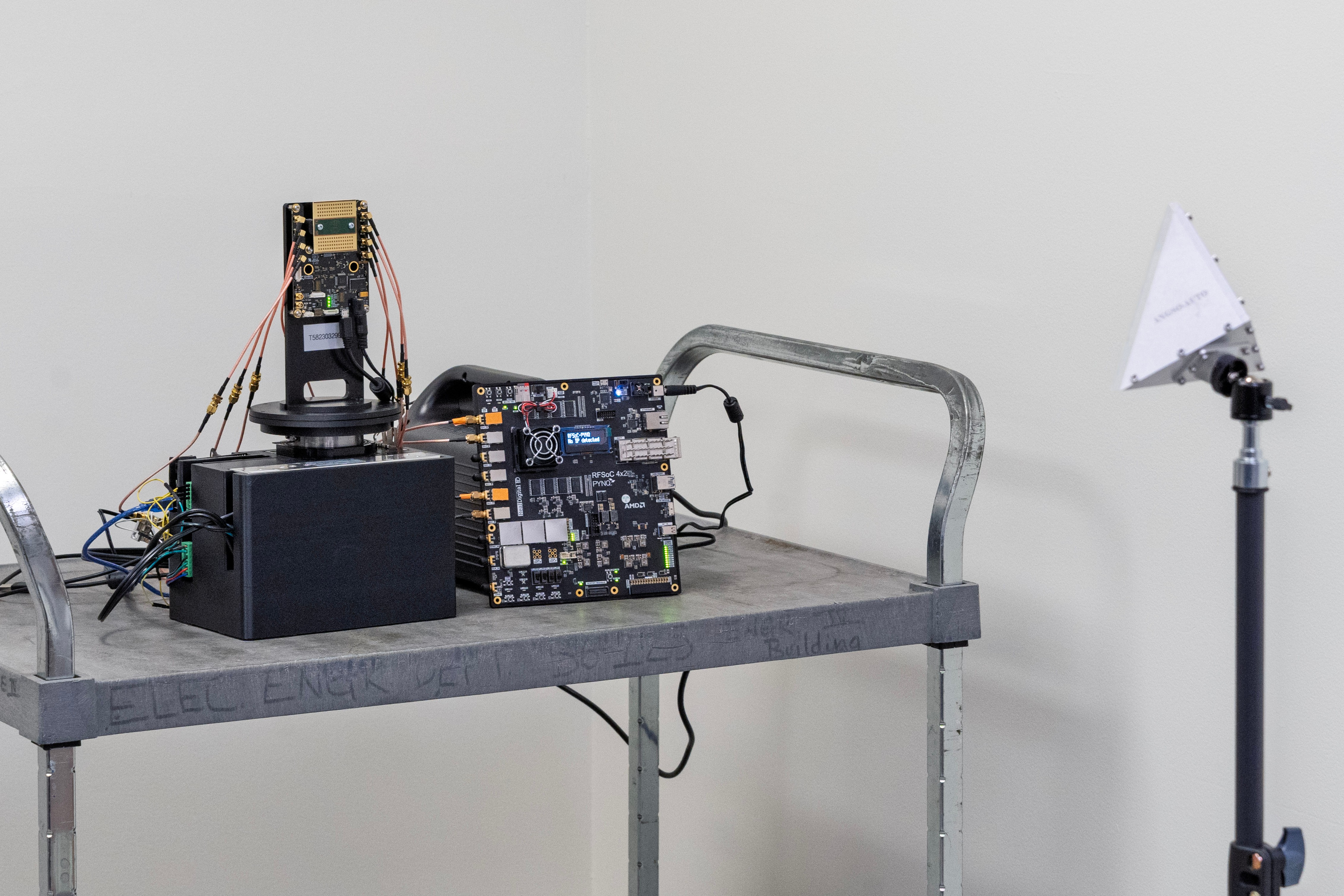}
    \caption{Photo of the equipment used during monostatic sensing experiments, with the phased arrays mounted on a rotation table and connected to the RFSoC board for processing. A corner reflector is visible in the scene.}
    \label{fig:monostatic}
\end{figure}

While our method is based on explicit characterization, other existing methods account for discrete beamforming through robust optimization, modelling any differences between continuous and discrete beams as noise in $\va(\theta)$ or $\vw$.
We consider one such technique, which minimizes the worst-case expected response over weight errors and a small sector around the null direction:
\begin{align}
    \begin{aligned}
    \min_{\tilde{\vw}\in\mathbb{C}^N}\quad & \max_{\theta\in\Theta_\mathrm{null}}\
        \big|\va(\theta)^{*}\tilde{\vw}\big|^2
            + \sigma^2\big\|\mathrm{diag}\big(\va(\theta)\big)\tilde{\vw}\big\|_2^2\\
    \mathrm{s.t.}\quad & \va(\theta_\mathrm{lobe})^{*}\tilde{\vw} = 1.
    \end{aligned}
\end{align}
In our experiments, we consider $\Theta_\mathrm{null} = \{\theta_\mathrm{null}, \theta_\mathrm{null} \pm 1^\circ\}$.
Just as in our other baseline, nearest-setting rounding is used to map these continuous weights to discrete achievable ones.

\begin{figure*}[t]
  \centering
  \includegraphics[width=\textwidth]{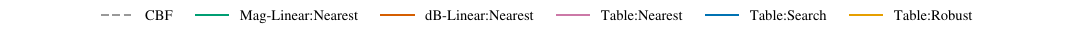}\\[-1ex]
  \subfloat[Measured radiation pattern.\label{fig:null_pattern}]{\includegraphics[width=0.32\textwidth]{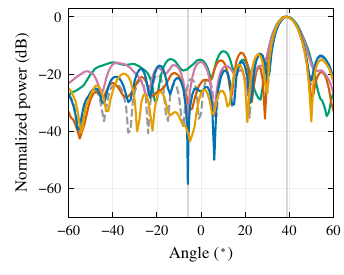}}\hfill
  \subfloat[Fine scan around the null.\label{fig:null_zoom}]{\includegraphics[width=0.32\textwidth]{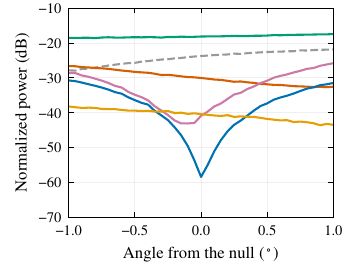}}\hfill
  \subfloat[CDF of null depth.\label{fig:null_cdf}]{\includegraphics[width=0.32\textwidth]{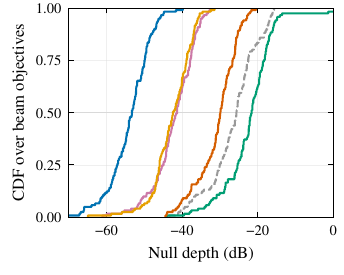}}
  \caption{Measured nulling performance, repeated over 121 trials, comparing beams using simple linear models (Mag-Linear:Nearest, dB-Linear:Nearest) to those that incorporate the measured tables (Table:Nearest, Table:Search, Table:Robust) with and without search or robust techniques, as well as beams without a null at all  (CBF). (a) Radiation pattern plot with a null at $-6^{\circ}$ and lobe at $39^{\circ}$. (b) Zoomed-in fine scan around the null, to more clearly show the depth difference. (c) Empirical cumulative distribution of the achieved null depth.}
  \label{fig:null_results}
\end{figure*}

\subsection{Direction of Arrival Estimation}
Direction of arrival (DoA) estimation methods aim to find the angle at which one or more sources are located compared to the array.
It is often desirable to do this using $M<N$ measurements $\vy$, taken using a beam sweep of  $\mW = [\vw_1,\dots,\vw_M]^{*} \in \mathbb{C}^{M\times N}$, lying within the regime of compressed sensing \cite{compressive_beamforming,sparse_doa}.
Many techniques exist to accomplish this, so we consider a simple one where the DoA is estimated with a dictionary $\vd(\theta) = \mW \va(\theta)$ on a $0.1^\circ$ grid:
\begin{align}
  \hat\theta = \arg\max_\theta \frac{|\vd(\theta)^{*}\vy|}{\|\vd(\theta)\|_2}.
\end{align}

It is well known that this method performs best when the items in the dictionary have low coherence \cite{compressive_beamforming}, defined as
\begin{align}
  \mu(\theta_i,\theta_j) = \frac{\big|\vd(\theta_i)^{*}\vd(\theta_j)\big|}
                                {\|\vd(\theta_i)\|_2\,\|\vd(\theta_j)\|_2}.
\end{align}
Continuous beams can be drawn as
$\tilde{\vw}_1,\dots,\tilde{\vw}_M \overset{\mathrm{i.i.d.}}{\sim} \mathcal{CN}(\bm{0},\sigma^2\mI_N)$,
which with high probability yield a dictionary with low coherence.
However, projecting these continuous beams to the discrete set $\bm{\mathcal{W}}$ through nearest-setting rounding does not preserve this structure.

Instead, we use a search to optimize the entire discrete measurement codebook $\mW$, minimizing the coherence between angles at least $\Delta$ ($6^\circ$ in our experiment) apart:
\begin{align}
  \begin{aligned}
    \min_{\vw_1,\dots,\vw_M \in \bm{\mathcal{W}}} \quad & \max_{|\theta_i - \theta_j| \ge \Delta} \mu(\theta_i, \theta_j) \\ 
    \mathrm{s.t.} \quad &
      \beta^{-1} \|\vw_{m,\mathrm{init}}\|_2^2 \le \|\vw_m\|_2^2 \le \beta \, \|\vw_{m,\mathrm{init}}\|_2^2, \\
    & m = 1, \dots, M,
  \end{aligned}
\end{align}
keeping each beam's power within $\beta = \pm 0.5$~dB of its initial value.
In our experiments, we replace the maximum by a smooth approximation, the $\ell_p$ norm of the pairwise coherences.

\section{Experimental Results}
\label{sec:results}

In our experiments, we use Sivers Semiconductors BFM06010 modules \cite{sivers_BFM06010} configured to use a center frequency of 60.48~GHz.
This array has $N = 16$ elements, arranged in a linear fashion, and its vector modulators have $b = 6$ bits of I/Q precision ($2^{2b} = 4,096$ states per element).

For signal generation and processing, we use a RealDigital RFSoC4x2 board with an AMD Zynq UltraScale+ ZU48DR RFSoC \cite{rfsoc}, creating, capturing, and processing complex tones and chirp signals with custom software and FPGA bitstreams.
To measure array responses, radiation patterns, and sensing performance at multiple angles, a stepper motor-based turntable was used.
A photo of the setup is shown in Fig.~\ref{fig:monostatic}.

Experiments were conducted in lab, outdoor, and anechoic chamber environments, in both monostatic (a single array faces a scene or one or more point targets) and bistatic (two arrays are placed at a far-field distance away from each other) configurations.

The array response was measured at increments of $1^\circ$ to create a measured manifold.
This manifold is used for the null and lobe experiments, and an interpolated version is used for the compressed sensing grid.
In traditional array calibration, these same measurements are fit to a closed-form model.
However, for simplicity, we use the measurements directly, isolating beam design error (i.e., from the selection of each element's discrete settings) from calibration error (i.e., from fitting a complicated calibration model with the relationships between elements across rotations).

Characterization experiments were performed across all transmit and receive elements on three separate units at two center frequencies.
Variation was observed across these measurements, motivating the need for this type of characterization rather than relying on a mathematical model.
For consistency, only one device and frequency were used for the remaining experiments.
The gain and phase response across control setting is shown in Fig.~\ref{fig:vga_amp_phase}.

To evaluate the benefit of the measured beam weight tables and the search method, over-the-air experiments are performed using our system.

\subsection{Null Forming}

For the null forming experiments, a second array was used as an illuminating transmitter, forming a bistatic link to measure radiation patterns.
Beams were designed using linear models (Mag-Linear and dB-Linear) and measured tables (Table), employing both rounding (Nearest) and task-specific (Search) discrete design strategies, along with the robust method (Robust).
The objectives tested included 121 null directions from $-60^\circ$ to $60^\circ$, with lobe directions randomly drawn between $-49^\circ$ and $49^\circ$ at least $20^\circ$ away from the null.

As shown in Fig.~\ref{fig:null_results}, all methods based on the measured tables tend to outperform those based on simple models by at least 10 dB, or even 20 dB in the case of the search method.
Additionally, while the robust optimization approach fulfills its objective of creating a wider null, it does not also yield a deeper null.
This shows that knowing and using the structure of the discrete possible weights is beneficial, rather than just treating it as an uncertainty or noise on top of continuous beam weights.

\begin{figure}[!t]
    \centering
    \includegraphics[width=\linewidth]{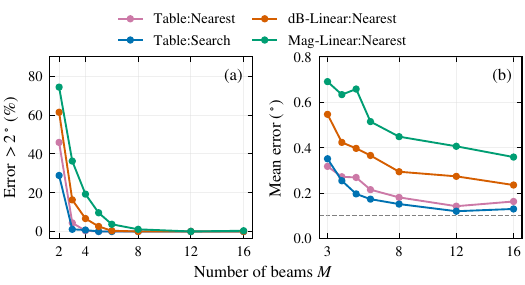}
    \caption{Measured DoA estimation error with a varying number of sparse probing beams, collected with maximum transmit power (SNR $> 30$ dB). (a) Percentage of trials with error above $2^\circ$. (b) Mean error of trials with error $\leq 2^\circ$, shown where every design retains at least half its trials. Dashed line: $0.1^\circ$ estimator grid step.}
    \label{fig:cs_M}
\end{figure}
\begin{figure}[!t]
    \centering
    \includegraphics[width=\linewidth]{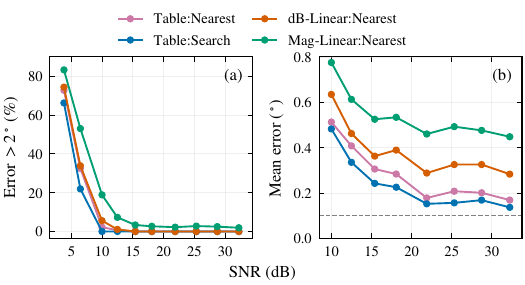}
    \caption{Measured DoA estimation error for various SNRs, with $M = 8$ probing beams. (a) Percentage of trials with error above $2^\circ$. (b) Mean error of trials with error $\leq 2^\circ$, shown where every design retains at least half its trials. Dashed line: $0.1^\circ$ estimator grid step.}
    \label{fig:cs_snr}
\end{figure}

\subsection{Direction of Arrival Estimation}
For the compressed sensing experiments, a single array was configured to transmit and receive simultaneously (i.e., a monostatic sensing configuration), with a corner reflector placed in the scene as a point target.
The experiment was conducted for 9 reflector locations between $-40^\circ$ and $40^\circ$, and repeated across 30 random draws of the compressive beams.
Additionally, number of probing beams $M$ and transmit power were swept, the latter effectively sweeping the signal-to-noise ratio (SNR).

The DoA estimation was evaluated in terms of its failure rate (when the error exceeds $2^\circ$, i.e., when an incorrect maximum on the grid was chosen) and its accuracy.
In all cases, the table methods resulted in more accurate DoA estimates than those based on the simple models.
Also, the search method offers a modest improvement compared to the rounding approach.
This result holds across the number of probing beams (in Fig.~\ref{fig:cs_M}) and SNR (in Fig.~\ref{fig:cs_snr}).

\section{Conclusion}
\label{sec:conclusion}
In this paper, we showed that characterizing analog beamformer front-ends allows off-the-shelf phased arrays to realize sophisticated beamforming techniques with high precision.
Combining this characterization with offline discrete optimization further improves upon simple nearest-weight projection.
Downstream tasks benefit directly from being able to both better set the beams (e.g., for stronger interference rejection) and better know the beams (e.g., for more accurate estimation).
Valuable future work may include learning beam designs directly over these front-end non-idealities and deriving analytical performance bounds under discrete, non-ideal beam control.

\bibliographystyle{IEEEtran}
\bibliography{IEEEabrv,refs, refs_thesis}

\end{document}